\documentclass[a4paper,11pt]{article}
\usepackage[T1]{fontenc}
\usepackage{jheppub}
\usepackage{amsmath,amssymb,graphicx,booktabs}

\newcommand{\rp}{r_+}

\newcommand{\kN}{k_N}
\newcommand{\dd}{\mathrm{d}}
\newcommand{\ee}{\mathrm{e}}
\newcommand{\ii}{\mathrm{i}}
\newcommand{\PV}{\operatorname{PV}}
\newcommand{\Imag}{\operatorname{Im}}
\newcommand{\ncl}{\mathrm{cl}}

\title{\boldmath Quantum monopole Love numbers of near-extremal black holes with massive moduli}

\author[a]{Hoang Van Quyet}
\affiliation[a]{Department of Physics, Hanoi Pedagogical University 2, Xuan Hoa, Phu Tho, Vietnam}
\emailAdd{hoangvanquyet@hpu2.edu.vn}

\abstract{%
Near-extremal charged black holes acquire quantum corrections to their linear response from the Schwarzian mode of the AdS$_2$ throat. For a minimally coupled massless scalar a shift symmetry forbids a static monopole response. We study the monopole sector of Einstein--Maxwell--moduli theories, in which the gauge kinetic function breaks the shift symmetry, the moduli are massive at the attractor point, and the throat carries an operator of dimension $\Delta_0>1$ with $\Delta_0(\Delta_0-1)=m^2r_+^2$. The classical static problem is solved exactly at any temperature in terms of Legendre functions, and the normalization of the Schwarzian response is derived analytically for arbitrary $\Delta_0$. The dissipative Love number is enhanced at low energy as $(E/E_b)^{-(\Delta_0-1/2)}$. The static response is finite and scheme independent unless $2\Delta_0$ is an odd integer, and it approaches the classical thermal value up to corrections of order $E_b/E$. At $\Delta_0=3/2$ it runs with $B_0=(r_+E_b)^2(32E/E_b+1)/256$, and classical matching fixes the $k^4$ and $k^2$ terms of the counterterm polynomial. For every integer $\Delta_0\ge2$ the static logarithm vanishes, while a frequency-dependent running proportional to $\omega^2\ln\mu$ is present with a positive coefficient at leading order in $\omega$. A matching of three asymptotic regions gives the s-wave absorption cross section, and the square-root threshold at $\omega=E$ produces a late-time tail decaying as $t^{-3/2}$. Examples include dilaton systems with two different gauge couplings, for which $\Delta_0=\tfrac12+\sqrt{\tfrac14+2a_1a_2}$ can be irrational, and the dilaton--axion sector of the heterotic charge function.}


\begin{document}
\maketitle
\flushbottom

%=====================================================================
\section{Introduction}
\label{sec:intro}
%=====================================================================
Near-extremal black holes provide a well-controlled setting in which quantum gravitational effects remain important at arbitrarily low temperature. Below the scale $E_b\sim1/(r_+S_0)$ the dynamics of the AdS$_2$ throat is governed by a Schwarzian mode~\cite{Preskill:1991tb,Maldacena:2016upp,Jensen:2016pah,Engelsoy:2016xyb,Stanford:2017thb,Kitaev:2017awl}, whose fluctuations dominate the low-temperature thermodynamics~\cite{Nayak:2018qej,Iliesiu:2020qvm,Heydeman:2020hhw}. Ref.~\cite{Cano:2026jhep076} showed that they also modify the tidal response of near-extremal Reissner--Nordstr\"om (RN) black holes: Love numbers, defined from the retarded Green function~\cite{Binnington:2009bb,Damour:2009vw,Kol:2011vg,Hui:2021vcv,LeTiec:2020spy,Charalambous:2021mea}, acquire a nontrivial dependence on $E/E_b$, and for $\ell\ge1$ they run logarithmically with the renormalization scale.

That analysis concerns a massless scalar. For $\ell=0$ the shift $\Phi\to\Phi+c$ forces the static response to vanish and the monopole is purely dissipative. Realistic compactifications contain moduli coupled to the gauge fields through $\mathfrak f_{ab}(\phi)F^a\!\cdot\!F^b$. At the horizon they flow to attractor values~\cite{Ferrara:1995ih,Ferrara:1996dd,Goldstein:2005hq,Sen:2005wa,Sen:2005iz} that are insensitive to their asymptotic values~\cite{Heidenreich:2026jhep081}. Around the attractor point the shift symmetry is broken, the moduli acquire a mass $m\sim1/r_+$, and the $\ell=0$ sector of the throat contains an operator of dimension $\Delta_0>1$, in general not an integer. We ask how the dissipative and static monopole Love numbers depend on $\Delta_0$ and $E/E_b$, when logarithms and renormalization-group running appear (in particular at the integer values realized in string compactifications), and what the response looks like in the time domain and in absorption.

The main results are the following.
\begin{enumerate}
\item The dimension $\Delta_0$ follows from the Hessian of the charge function. For a dyonic dilaton $\Delta_0=\tfrac12+\sqrt{\tfrac14+2a^2}$, and for two gauge fields with couplings $a_1,a_2$ one finds $\Delta_0=\tfrac12+\sqrt{\tfrac14+2a_1a_2}$ (Sec.~\ref{sec:setup}).
\item The classical static problem is solved exactly at any temperature by Legendre functions (Sec.~\ref{sec:classical}). The normalization of the Schwarzian response is derived analytically for arbitrary $\Delta$ (Sec.~\ref{sec:schw}); it confirms the dissipative formula and fixes the static one.
\item The static response is finite and scheme independent for $2\Delta_0\notin\mathbb N$ and tends to the classical thermal Love number with corrections of order $E_b/E$. At $\Delta_0=3/2$ it runs; classical matching fixes the $k^4$ and $k^2$ terms of the counterterm polynomial and exposes a leading quantum logarithm proportional to $(r_+E_b)^2\ln(E/E_b)$ (Sec.~\ref{sec:static}).
\item For every integer $\Delta_0=n+1\ge2$ the static logarithm vanishes, but the coefficient of $\omega^2\ln\mu$ is positive at leading order in $\omega$ and is given in closed form (Sec.~\ref{sec:dyn}).
\item A three-region matching gives the s-wave absorption cross section, and the threshold at $\omega=E$ produces a late-time tail with the universal exponent $-3/2$ (Sec.~\ref{sec:thr}).
\end{enumerate}

%=====================================================================
\section{Einstein--Maxwell--moduli theory and the monopole spectrum}
\label{sec:setup}
%=====================================================================
\subsection{Conventions and background}
We use $\hbar=c=1$, signature $(-,+,+,+)$ and $\kN\equiv\tfrac12\kappa_4^2=4\pi G$, following~\cite{Heidenreich:2026jhep081}. The action is
\begin{equation}
S=\int\!\dd^4x\sqrt{-g}\Big[\frac{R}{4\kN}-\frac12G_{ij}(\phi)\nabla_\mu\phi^i\nabla^\mu\phi^j-\frac14\,\mathfrak f_{ab}(\phi)F^a_{\mu\nu}F^{b\,\mu\nu}\Big].
\label{eq:action}
\end{equation}
The gauge term is $-\tfrac12\mathfrak f_{ab}F^a\!\cdot\!F^b$ in the notation of~\cite{Heidenreich:2026jhep081} (eq.~(2.1)), where $F\!\cdot\!F=\frac12F_{\mu\nu}F^{\mu\nu}$ is the form norm. The conserved charges are defined by Gauss's law, $\mathfrak f_{ab}F^b_{tr}=q_a/(4\pi r^2)$ and $F^a_{\theta\varphi}=p^a\sin\theta/(4\pi)$ on a spherically symmetric configuration, and
\begin{equation}
Q^2(\phi)=\mathfrak f^{ab}(\phi)\,q_aq_b+\mathfrak f_{ab}(\phi)\,p^ap^b ,
\end{equation}
where $\theta$-terms are treated in Sec.~\ref{sec:two}. With these conventions the electromagnetic energy density is $\rho=Q^2/(32\pi^2r^4)$ and the Einstein equations $G^\mu{}_\nu=2\kN T^\mu{}_\nu$ on the RN background hold if and only if $r_+r_-=\kN Q^2/(16\pi^2)$ (Appendix~\ref{app:mass}). The extremal solution has $\partial_iQ^2(\phi_h)=0$ and $\rp^2=\kN Q^2(\phi_h)/(16\pi^2)$; its near-horizon geometry is AdS$_2\times S^2$ with equal radii $\rp$. These relations agree with eq.~(2.19) of~\cite{Heidenreich:2026jhep081}, $A_h=\kN Q^2/(4\pi)$ in four dimensions. We define
\begin{equation}
S_0=\frac{\pi\rp^2}{G}=\frac{4\pi^2\rp^2}{\kN}=\frac{Q^2}{4},\qquad
E_b=\frac{\pi}{\rp S_0}=\frac{\kN}{4\pi\rp^3},\qquad k\equiv\sqrt{2E/E_b}.
\label{eq:scales}
\end{equation}
Throughout, $E\ll S_0/\rp$ and $\rp|\omega|\ll1$, as in~\cite{Cano:2026jhep076}.

\subsection{\texorpdfstring{Decoupling of the $\ell=0$ moduli perturbation}{Decoupling of the l=0 moduli perturbation}}
\label{sec:decoupling}
The $\ell=0$ scalar perturbation $\delta\phi^i$ is sourced, at linear order, only by $\partial_i\partial_jQ^2\,\delta\phi^j$, because the first derivative $\partial_iQ^2$ vanishes at the attractor. In the same sector, the metric perturbation $\delta g_{\mu\nu}$ and the gauge perturbation $\delta A^a_\mu$ carry no propagating degrees of freedom: spherically symmetric Einstein--Maxwell theory obeys Birkhoff's theorem, so the only remaining freedom is a shift of the mass and charge, and Gauss's law fixes $\delta q_a=\delta p^a=0$ at fixed charges. Their couplings to $\delta\phi^i$ at linear order are proportional to $\partial_iQ^2(\phi_h)=0$, so $\delta\phi^i$ decouples (Appendix~\ref{app:mass}). For $\ell\ge1$ the photon and graviton have dynamical modes and mix with the moduli.

\subsection{Mass of the moduli and monopole dimension}
The decoupled perturbation is a scalar field in AdS$_2$ with mass matrix
\begin{equation}
(m^2)^i{}_j\,\rp^2=\frac{1}{2\kN\,Q^2}\,G^{ik}\,\partial_k\partial_jQ^2\Big|_{\phi_h}.
\label{eq:mass}
\end{equation}
Its eigenvalues define the throat dimensions through $\Delta_0(\Delta_0-1)=m^2\rp^2$, i.e.\ $\Delta_0=\frac12+\sqrt{\frac14+m^2\rp^2}$; for $m^2=0$, $\Delta_0=1$. The same potential, $U=Q^2(\phi)/(32\pi^2r^4)$, governs the perturbation on the full extremal background, which is used in Sec.~\ref{sec:classical}.

\subsection{Dyonic dilaton}
Consider the Einstein--Maxwell--dilaton system~\cite{Gibbons:1987ps,Garfinkle:1990qj}, $S=\int\dd^4x\sqrt{-g}\,[\frac{R}{4\kN}-\frac{1}{2\kN}(\nabla\Phi)^2-\frac14\ee^{-2a\Phi}F_{\mu\nu}F^{\mu\nu}]$, which is eq.~\eqref{eq:action} with $\phi=\Phi/\sqrt{\kN}$ and $G_{\phi\phi}=1$. For nonzero electric and magnetic charges $q_e,q_m$ of the same field strength (a finite attractor point requires $q_eq_m\neq0$),
\begin{equation}
Q^2(\Phi)=\ee^{-2a\Phi}q_e^2+\ee^{2a\Phi}q_m^2,\qquad \partial_\Phi^2Q^2\big|_{\Phi_h}=4a^2Q^2 ,
\end{equation}
so that $m^2\rp^2=\partial_\Phi^2Q^2/(2Q^2)=2a^2$ and
\begin{equation}
\Delta_0(a)=\frac12+\sqrt{\frac14+2a^2}.
\label{eq:Delta0}
\end{equation}
Table~\ref{tab:bench} lists benchmark values; $a=1$ is the heterotic (NSNS) coupling and $a=\sqrt3$ the Kaluza--Klein one. The value $m^2\rp^2=2$ at $a=1$ is consistent with the structure of the Hessian of the black-hole potential at supersymmetric critical points~\cite{Ferrara:1996dd}.
\begin{table}[tbp]
\centering
\begin{tabular}{lccp{4.4cm}}
\toprule
Model & $a$ & $\Delta_0$ & Logarithm at $\omega=0$\\
\midrule
RN (decoupled dilaton) & $0$ & $1$ & none (shift symmetry)\\
first half-integer & $\sqrt{3/8}$ & $3/2$ & present\\
heterotic (NSNS) & $1$ & $2$ & none; $\omega^2\ln\mu$ at $\omega\neq0$\\
Kaluza--Klein & $\sqrt3$ & $3$ & none; $\omega^2\ln\mu$ at $\omega\neq0$\\
generic & --- & $\notin\tfrac12\mathbb N$ & none (finite)\\
\bottomrule
\end{tabular}
\caption{Benchmark dilaton couplings. Integer $\Delta_0=n+1$ occurs at $a^2=n(n+1)/2$, half-integer $\Delta_0=n+\tfrac12$ at $a^2=(4n^2-1)/8$.}
\label{tab:bench}
\end{table}

%=====================================================================
\section{Classical throat and far zone}
\label{sec:classical}
%=====================================================================
\subsection{\texorpdfstring{Exact far-zone solution at $T=0$}{Exact far-zone solution at T=0}}
\label{sec:farzone}
For $a\neq0$ and $q_eq_m\neq0$ the shift $\Phi\to\Phi+\Phi_h$, combined with a rescaling of the gauge field, is a symmetry of the action and changes $q_e/q_m$ by a constant factor, so one may choose $\Phi_h=0$, i.e.\ $q_e=q_m$, without loss of generality. The dyonic dilaton background is then exactly extremal RN with $\Phi=0$: the dilaton source $\propto\ee^{-2a\Phi}q_e^2-\ee^{2a\Phi}q_m^2$ vanishes and $F_{\mu\nu}F^{\mu\nu}=0$. The static $\ell=0$ perturbation then satisfies, with $f=(1-\rp/r)^2$,
\begin{equation}
\frac{1}{r^2}\frac{\dd}{\dd r}\Big(r^2f\,\frac{\dd\Phi}{\dd r}\Big)=\Delta_0(\Delta_0-1)\frac{\rp^2}{r^4}\,\Phi .
\end{equation}
In terms of $w=1-\rp/r$ this reads $\partial_w(w^2\partial_w\Phi)=\Delta_0(\Delta_0-1)\Phi$, with the exact solution
\begin{equation}
\Phi=a\,w^{\Delta_0-1}+b\,w^{-\Delta_0}.
\label{eq:farzone}
\end{equation}
In the intermediate zone, $w\simeq(r-\rp)/\rp\ll1$, the two terms are the source and response series of AdS$_2$, and the Love number is defined as in~\cite{Cano:2026jhep076} by $\hat\chi_0=\frac12\,b/a$. At $T=0$ horizon regularity selects $b=0$: classically the extremal black hole has no static monopole response. The solution $\Phi=w^{\Delta_0-1}\to1-(\Delta_0-1)\rp/r$ carries a $1/r$ tail that belongs to the source series and vanishes at $\Delta_0=1$.

\subsection{Exact static solution at any temperature}
\label{sec:thermal}
At temperature $T$ the background is RN with horizons $r_\pm$, $\rho\equiv r_-/r_+$, $r_+-r_-=4\pi\rp^2T$ and $r_+r_-=\kN Q^2/(16\pi^2)$. Because $g^{tt}g^{rr}=-1$ for any $f(r)$, the gauge-field invariants and hence the scalar source depend only on $r$ and on the fixed charges, so the source at $\phi_h$ vanishes at every $T$ and the background remains exactly the non-extremal RN solution. The potential is therefore $m^2(r)=\Delta_0(\Delta_0-1)\,r_+r_-/r^4$ for all $T$, and the static equation is
\begin{equation}
\frac{\dd}{\dd r}\Big[(r-r_+)(r-r_-)\frac{\dd\Phi}{\dd r}\Big]=\Delta_0(\Delta_0-1)\,\frac{r_+r_-}{r^2}\,\Phi .
\end{equation}
In the variable $y=1/r$ the only singular points are $y=1/r_\pm$ and $y=\infty$, and the substitution $\zeta=[2\rho\,r_+y-(1+\rho)]/(1-\rho)$ turns the equation into Legendre's equation $\partial_\zeta[(\zeta^2-1)\partial_\zeta\Phi]=\Delta_0(\Delta_0-1)\Phi$. The solution regular at the horizon is therefore, at every $T$,
\begin{equation}
\Phi=P_{\Delta_0-1}(1+2z)={}_2F_1(1-\Delta_0,\Delta_0;1;-z),\qquad z=\frac{r_-\,(r-r_+)}{r\,(r_+-r_-)} .
\label{eq:legendre}
\end{equation}
For $z\gg1$,
\begin{equation}
P_\nu(1+2z)\simeq\frac{\Gamma(\nu+\frac12)}{\sqrt\pi\,\Gamma(\nu+1)}(4z)^{\nu}+\frac{\Gamma(-\nu-\frac12)}{\sqrt\pi\,\Gamma(-\nu)}(4z)^{-\nu-1},\qquad \nu=\Delta_0-1,
\end{equation}
and $z=\rho\,w/(1-\rho)$ is linear in $w$. Reading off $a$ and $b$ in~\eqref{eq:farzone} gives the classical Love number at any $T$,
\begin{equation}
\hat\chi_0^{\ncl}(\omega=0)=\frac12\frac{b}{a}=\frac12\,\frac{\Gamma(\frac12-\Delta_0)\,\Gamma(\Delta_0)}{\Gamma(\Delta_0-\frac12)\,\Gamma(1-\Delta_0)}\Big(\frac{1-\rho}{4\rho}\Big)^{2\Delta_0-1},\qquad \frac{1-\rho}{4}=\pi\rp T .
\label{eq:lamcl_exact}
\end{equation}
For $\rho\to1$ this reduces to the near-extremal result of~\cite{Cano:2026jhep076}, which also gives the frequency dependence,
\begin{equation}
\hat\chi^{\ncl}_0(\omega)=\frac12\,(\pi\rp T)^{2\Delta_0-1}\,\frac{\Gamma(\tfrac12-\Delta_0)\,\Gamma(\Delta_0-\ii w_T)}{\Gamma(\Delta_0-\tfrac12)\,\Gamma(1-\Delta_0-\ii w_T)},\qquad \pi\rp T=\tfrac12\rp E_b\,k,\quad w_T=\frac{\beta\omega}{2\pi}.
\label{eq:chicl}
\end{equation}
Three features are used below. First, $\lambda_0^\ncl$ vanishes at integer $\Delta_0$ because $1/\Gamma(1-\Delta_0)=0$. Second, it has a pole, hence a logarithm, at half-integer $\Delta_0$ from $\Gamma(\tfrac12-\Delta_0)$. Third, at $\omega\neq0$ the Gamma function in the denominator no longer vanishes, so integer $\Delta_0$ also produces logarithms. These are the classical origin of the quantum results of Secs.~\ref{sec:static} and~\ref{sec:dyn}.

%=====================================================================
\section{Schwarzian dressing and normalization}
\label{sec:schw}
%=====================================================================
Below $E_b$ the throat operator $\mathcal O$ of dimension $\Delta_0$ is coupled to the Schwarzian mode. The retarded Green function in a microcanonical state of energy $E$ is a sum over intermediate energies $E'$ weighted by the Schwarzian density of states and matrix elements~\cite{Mertens:2017mtv}. Following~\cite{Cano:2026jhep076}, with $p=2E'/E_b$, $q=k^2=2E/E_b$ and $\varpi=2\omega/E_b$,
\begin{equation}
\hat G^R(\omega)=\frac{2A_\Delta}{E_b}\int_0^\infty\!\dd p\,\ee^{-\epsilon p}\,F_\Delta(p)\,\frac{p-q}{(p-q)^2-(\varpi+\ii0^+)^2},\qquad A_\Delta=\frac{(E_b/2)^{2\Delta}}{\pi^2\,\Gamma(2\Delta-1)},
\label{eq:GR}
\end{equation}
\begin{equation}
F_\Delta(p)=\sinh\!\big(2\pi\sqrt p\big)\prod_{s_1,s_2=\pm}\Gamma\!\big(\Delta+\ii s_1k+\ii s_2\sqrt p\big),
\label{eq:F}
\end{equation}
where $\epsilon$ is a short-time regulator. The imaginary part is finite: $\Imag\hat G^R=(\pi A_\Delta/E_b)[F_\Delta(q+\varpi)-F_\Delta(q-\varpi)\Theta(q-\varpi)]$.

\paragraph{Normalization.} The Love-number response is $\hat\chi_0=\kappa_\Delta\,\rp^{2\Delta-1}\hat G^R$, where $\kappa_\Delta$ is a dimensionless constant fixed by requiring that the Schwarzian result reduce to~\eqref{eq:chicl} for $E\gg E_b$ at fixed $w_T$, so that $\varpi=2kw_T$. For $k\to\infty$, $u_\pm=\sqrt{k^2\pm2kw_T}=k\pm w_T+\mathcal O(1/k)$, and Stirling's formula $|\Gamma(\Delta+\ii y)|^2\simeq2\pi y^{2\Delta-1}\ee^{-\pi y}$ together with $\sinh2\pi u_\pm\simeq\frac12\ee^{2\pi(k\pm w_T)}$ gives
\begin{equation}
F_\Delta(k^2\pm\varpi)\simeq\pi\,(2k)^{2\Delta-1}\,|\Gamma(\Delta+\ii w_T)|^2\,\ee^{\pm\pi w_T},
\end{equation}
hence $\Imag\hat G^R\simeq(2\pi^2A_\Delta/E_b)(2k)^{2\Delta-1}|\Gamma(\Delta+\ii w_T)|^2\sinh\pi w_T$. On the classical side, the reflection formula $1/\Gamma(1-\Delta-\ii w)=\Gamma(\Delta+\ii w)\sin\pi(\Delta+\ii w)/\pi$ and $\Gamma(\frac12-\Delta)\Gamma(\frac12+\Delta)=\pi/\cos\pi\Delta$ turn~\eqref{eq:chicl} into
\begin{equation}
\Imag\hat\chi_0^\ncl=\frac{(\frac12\rp E_bk)^{2\Delta-1}}{2\,\Gamma(\Delta-\frac12)\Gamma(\Delta+\frac12)}\,|\Gamma(\Delta+\ii w_T)|^2\sinh\pi w_T .
\end{equation}
Equating the two expressions and using $A_\Delta/E_b=E_b^{2\Delta-1}2^{-2\Delta}/[\pi^2\Gamma(2\Delta-1)]$ gives $\kappa_\Delta=2^{-2\Delta}\Gamma(2\Delta-1)/[\Gamma(\Delta-\frac12)\Gamma(\Delta+\frac12)]$. The duplication formula $\Gamma(2\Delta-1)=2^{2\Delta-2}\pi^{-1/2}\Gamma(\Delta-\frac12)\Gamma(\Delta)$ then yields
\begin{equation}
\kappa_\Delta=\frac{\Gamma(\Delta)}{4\sqrt\pi\,\Gamma(\Delta+\frac12)}=\frac{4^{\Delta-1}\,\Gamma(\Delta)\Gamma(\Delta+1)}{\pi\,\Gamma(2\Delta+1)},
\end{equation}
where the second form follows from $\Gamma(2\Delta+1)=2^{2\Delta}\pi^{-1/2}\Gamma(\Delta+\frac12)\Gamma(\Delta+1)$. Writing $\hat\chi_0=\mathcal N_\Delta(\rp E_b)^{2\Delta-1}\sum_{\sigma=\pm}\int\!\dd p\,F_\Delta(p)/(p-q-\sigma\varpi)$ one obtains
\begin{equation}
\mathcal N_\Delta=\frac{\Gamma(\Delta)\,\Gamma(\Delta+1)}{4\pi^3\,\Gamma(2\Delta-1)\,\Gamma(2\Delta+1)},\qquad \mathcal N_{3/2}=\frac{1}{64\pi^2},\qquad \mathcal N_{n+1}=\frac{n!\,(n+1)!}{4\pi^3(2n)!\,(2n+2)!}.
\label{eq:Ndelta}
\end{equation}
At $\omega=0$ both signs of $\sigma$ contribute, so that the static response is
\begin{equation}
\lambda_0=2\mathcal N_\Delta(\rp E_b)^{2\Delta-1}\int\!\dd p\,\frac{F_\Delta(p)}{p-q}.
\end{equation}

\paragraph{Asymptotics.} For large $p$ at fixed $k$,
\begin{equation}
F_\Delta(p)=2\pi^2p^{2\Delta-1}\sum_{n\ge0}c_n(\Delta;k^2)\,p^{-n}+\mathcal O(\ee^{-2\pi\sqrt p}),\quad
c_0=1,\; c_1=\frac{2\Delta-1}{3}\big[\Delta(\Delta-1)-3k^2\big],
\label{eq:Fasym}
\end{equation}
as follows from the Stirling expansion of $\ln\Gamma$. We write $\mathcal Q_N(a;k^2)=\sum_{n=0}^Nc_n\,a^{N-n}$ for $N=2\Delta-1\in\mathbb N$. For $\Delta=3/2$ the series terminates: $c_1=\frac12-2k^2$ and $c_2=(k^2+\frac14)^2$ (Appendix~\ref{app:asym}).

%=====================================================================
\section{Dissipative monopole Love number}
\label{sec:diss}
\begin{figure}[tbp]
\centering
\includegraphics[width=\textwidth]{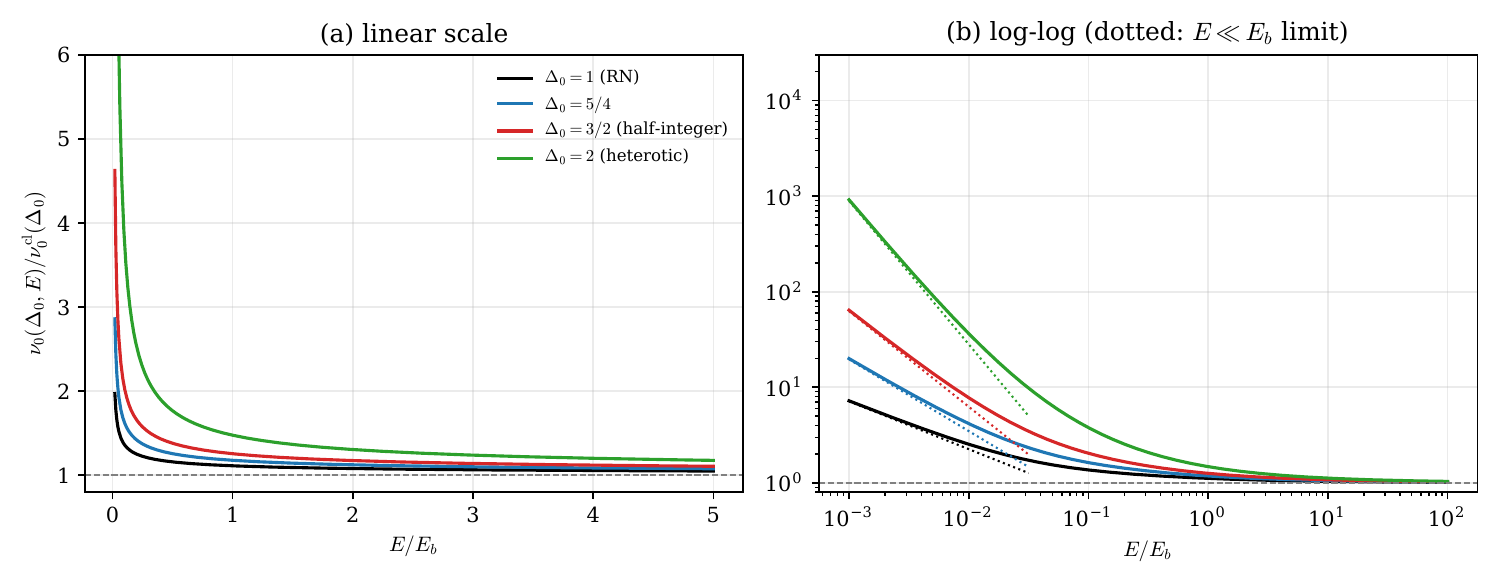}
\caption{$\nu_0(\Delta_0,E)/\nu_0^{\rm cl}(\Delta_0)$ versus $E/E_b$ on linear (left) and logarithmic (right) scales. Dotted lines show the $E\ll E_b$ limit.}
\label{fig:diss}
\end{figure}

%=====================================================================
Define $\nu_0$ by $\Imag\hat\chi_0=\nu_0\,\beta\omega+\dots$ with $\varpi=k\beta\omega/\pi$. Expanding~\eqref{eq:GR} at small $\omega$ gives $\nu_0=2\mathcal N_\Delta(\rp E_b)^{2\Delta-1}\,k\,F_\Delta'(k^2)$. At $p=k^2$ the factor $\Gamma(\Delta\pm\ii(\sqrt p-k))\to\Gamma(\Delta)^2$ is stationary, and
\begin{multline}
\nu_0(\Delta_0,E)=\frac{\Gamma(\Delta_0)^3\,\Gamma(\Delta_0+1)}{2\pi^3\,\Gamma(2\Delta_0-1)\,\Gamma(2\Delta_0+1)}\,(\rp E_b)^{2\Delta_0-1}\\
\times\sinh(2\pi k)\,\big|\Gamma(\Delta_0+2\ii k)\big|^2\Big[\pi\coth(2\pi k)-\Imag\psi(\Delta_0+2\ii k)\Big],
\label{eq:nu0}
\end{multline}
with $\psi$ the digamma function. The ratio to the classical value is
\begin{equation}
\frac{\nu_0(\Delta_0,E)}{\nu_0^{\ncl}(\Delta_0)}=\frac{2}{\pi^2}\,\frac{\sinh(2\pi k)\,|\Gamma(\Delta_0+2\ii k)|^2}{(2k)^{2\Delta_0-1}}\Big[\pi\coth(2\pi k)-\Imag\psi(\Delta_0+2\ii k)\Big].
\label{eq:nuratio}
\end{equation}
For $k\to\infty$ it tends to $1$, and for $k\to0$ it behaves as $\frac2\pi\Gamma(\Delta_0)^2(2k)^{1-2\Delta_0}\propto(E/E_b)^{-(\Delta_0-1/2)}$. At $\Delta_0=1$ it equals $\coth(2\pi k)+1/(2\pi k)$, in agreement with eq.~(1.6) of~\cite{Cano:2026jhep076}. A larger $\Delta_0$ gives a stronger low-energy enhancement (Fig.~\ref{fig:diss}).

%=====================================================================
\section{Static monopole Love number}
\label{sec:static}
%=====================================================================
\subsection{Spectral integral and classification}
At $\omega=0$,
\begin{equation}
\lambda_0(E)=2\mathcal N_{\Delta_0}(\rp E_b)^{2\Delta_0-1}\Big[\PV\!\!\int_0^\infty\!\dd p\,\frac{F_{\Delta_0}(p)}{p-k^2}\Big]_{\rm ren}+P_0(k^2),
\label{eq:lam}
\end{equation}
where $P_0$ is a polynomial in $k^2$ (finite local counterterms). By~\eqref{eq:Fasym}, with $\alpha_0\equiv2\Delta_0-1$:
\begin{itemize}
\item for $\alpha_0\notin\mathbb N$, all divergences are non-integer powers of $\epsilon$ and are removed by analytic continuation, $\PV\!\int_0^\infty p^s\dd p/(p-q)=-\pi q^s\cot\pi s$; no $\ln\mu$ appears;
\item for $\alpha_0=N\in\mathbb N$, the divergence $\mathcal Q_N(k^2;k^2)\ln(1/\epsilon)$ is present.
\end{itemize}
For $\Delta=n+1$ one has $|\Gamma(\Delta+\ii x)|^2=\frac{\pi x}{\sinh\pi x}\prod_{j=1}^n(j^2+x^2)$; with $x_\pm=\sqrt p\pm k$ the weight contains $x_+x_-=p-k^2$, so $\mathcal Q_N(k^2;k^2)=0$ and the integrand has no pole. As a check, for $\Delta=1$, $\mathcal Q_1=k^2+c_1=0$. For $\Delta=n+\tfrac12$ one has $|\Gamma(\Delta+\ii x)|^2=\frac{\pi}{\cosh\pi x}\prod_{j=1}^n((j-\frac12)^2+x^2)$ and, at $p=k^2$ ($x_-=0$, $x_+=2k$),
\begin{equation}
\mathcal Q_{2n}(k^2;k^2)=\prod_{j=1}^n\big(j-\tfrac12\big)^2\Big[\big(j-\tfrac12\big)^2+4k^2\Big]\neq0.
\end{equation}
This agrees with the classical behavior of Sec.~\ref{sec:thermal}: $\lambda_0^\ncl$ vanishes at integer $\Delta_0$ and has a pole at half-integer $\Delta_0$.

\subsection{\texorpdfstring{Non-resonant $\Delta_0$}{Non-resonant Delta0}}
\begin{figure}[tbp]
\centering
\includegraphics[width=\textwidth]{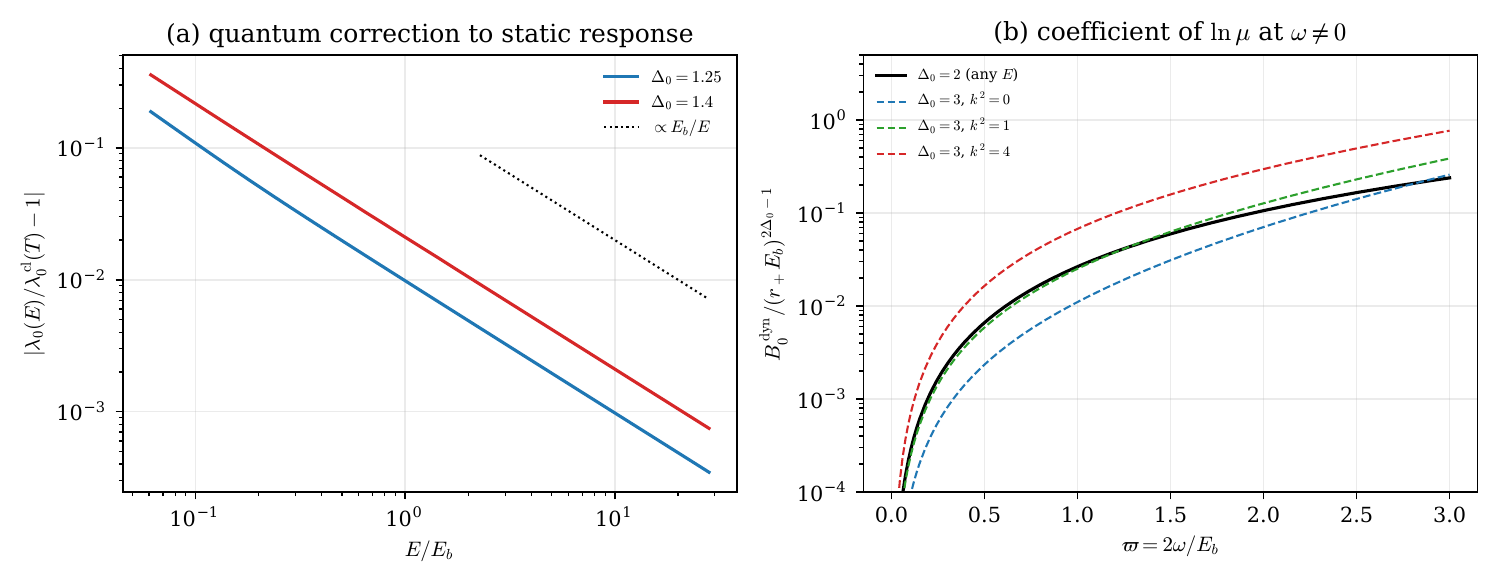}
\caption{(a) Relative quantum correction $|\lambda_0/\lambda_0^{\rm cl}-1|$ of the static response for non-resonant $\Delta_0$; it decays as $E_b/E$. (b) Coefficient of $\ln\mu$ at $\omega\neq0$ for the string benchmarks (Sec.~\ref{sec:dyn}).}
\label{fig:cld}
\end{figure}

For $\alpha_0\notin\mathbb N$ eq.~\eqref{eq:lam} contains no scheme dependence other than $P_0$. Evaluating it at $\Delta_0=5/4$ and $1.4$ and comparing with~\eqref{eq:chicl}, the ratio $\lambda_0/\lambda_0^\ncl$ approaches $1$ with a deviation proportional to $k^{-2}\propto E_b/E$ (Fig.~\ref{fig:cld}a and Appendix~\ref{app:num}). Requiring this classical limit excludes any polynomial in $k^2$ in $P_0$, so $P_0=0$, and the complete static Love number is
\begin{equation}
\lambda_0=\lambda_0^\ncl(T)+\Delta\lambda_0^{\rm quantum}(E),\qquad \Delta\lambda_0^{\rm quantum}=\mathcal O\big((r_+E_b)^{2\Delta_0-1}E_b/E\big).
\end{equation}
Since $\lambda_0^\ncl(T)\propto T^{2\Delta_0-1}$ vanishes as $T\to0$, consistent with Sec.~\ref{sec:farzone}, the response at $E\sim E_b$ is entirely quantum.

\subsection{\texorpdfstring{Resonant case $\Delta_0=3/2$}{Resonant case Delta0=3/2}}
\label{sec:resonant}
Here $F_{3/2}=2\pi^2\,\mathrm{Poly}(p)\,\sinh2\pi\sqrt p/[\cosh2\pi\sqrt p+\cosh2\pi k]$ with $\mathrm{Poly}(p)=p^2+(\frac12-2k^2)p+(k^2+\frac14)^2$, so $\mathcal Q_2(k^2;k^2)=k^2+\frac1{16}$. With $2\mathcal N_{3/2}=1/(32\pi^2)$ and $R_{3/2}=F_{3/2}-2\pi^2\mathrm{Poly}$,
\begin{equation}
\lambda_0(\mu,E)=\frac{(\rp E_b)^2}{16}\,\mathcal Q_2\ln\frac{\mu}{k^2}+\frac{(\rp E_b)^2}{32\pi^2}\,\PV\!\!\int_0^\infty\!\dd p\,\frac{R_{3/2}(p)}{p-k^2}+P_0(k^2),
\label{eq:lam32}
\end{equation}
where $\mu\equiv\ee^{-\gamma_E}/\epsilon$ is the dimensionless renormalization scale ($\epsilon$ is the regulator of eq.~\eqref{eq:GR}), so that the Euler constant of the regulated integral~\eqref{eq:regint} is absorbed in $\mu$. The beta function is
\begin{equation}
B_0\equiv\mu\frac{\dd\lambda_0}{\dd\mu}=\frac{(\rp E_b)^2}{256}\Big(32\frac{E}{E_b}+1\Big)>0 .
\end{equation}
Its large-$E$ part matches the classical result: near $\Delta_0=\frac32+\varepsilon$, eq.~\eqref{eq:chicl} has a pole $-1/(8\varepsilon)$ multiplying $X^{2+2\varepsilon}$ with $X=\tfrac12\rp E_bk$, which gives the coefficient $-\frac1{16}(\rp E_b)^2k^2$ of $\ln k$, the same as in~\eqref{eq:lam32}.

\subsection{Classical matching and the leading quantum correction}
\label{sec:P0}
\begin{figure}[tbp]
\centering
\includegraphics[width=\textwidth]{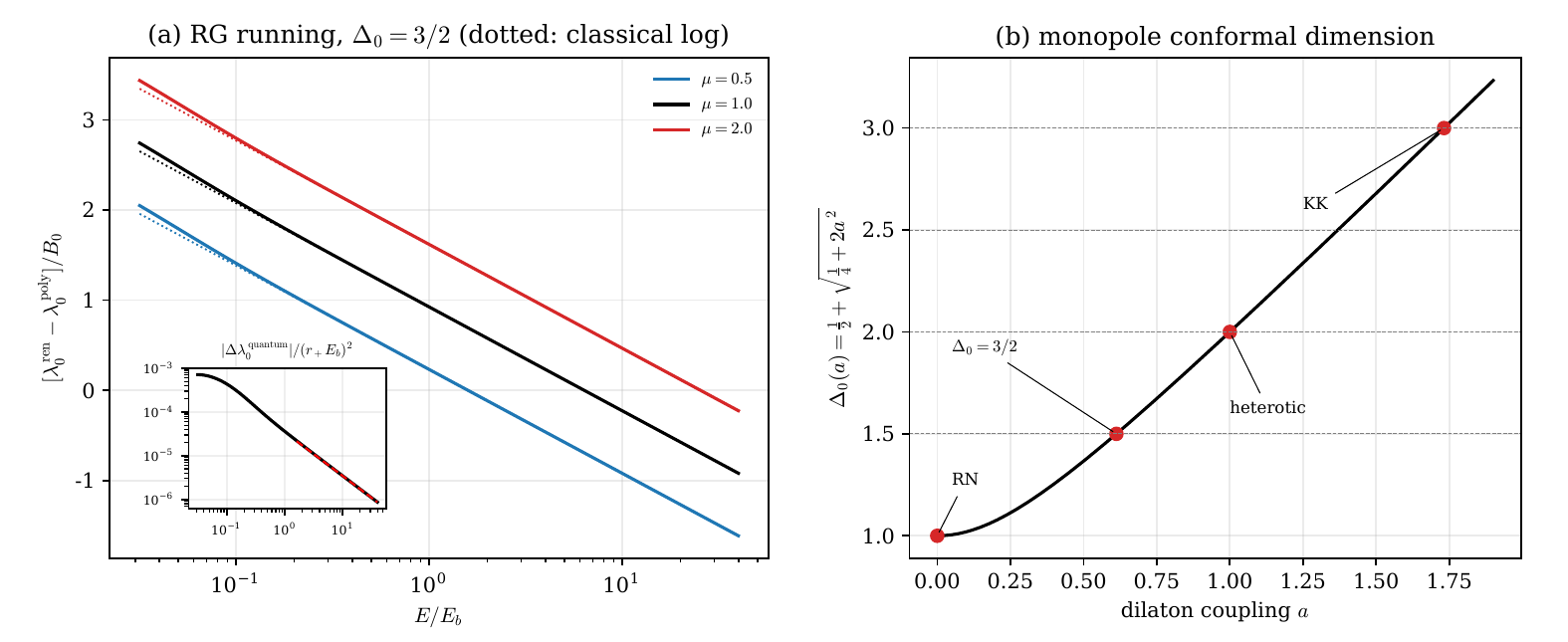}
\caption{(a) $[\lambda_0^{\rm ren}-\lambda_0^{\rm poly}]/B_0$ for $\Delta_0=3/2$ at $\mu=0.5,1,2$ with $P_0=0$; dotted lines show the classical logarithm. Inset: $|\Delta\lambda_0^{\rm quantum}|/(r_+E_b)^2$, the remainder of eq.~\eqref{eq:qcorr} after the classical term, the $\ln(\mu/k)$ term and the constants have been removed, so that it is independent of $\mu$; the red dashed line is its asymptote $17/(245760\,k^2)$. (b) The dimension $\Delta_0(a)$ with the RN, $\Delta_0=3/2$, heterotic and KK points.}
\label{fig:static}
\end{figure}

Let $B(k)\equiv\PV\!\int_0^\infty\dd p\,R_{3/2}/[2\pi^2(p-k^2)]$. A Sommerfeld expansion (Appendix~\ref{app:pv}) gives the following expansion; its terms $+\gamma_E$ come from $B(k)$, whereas the $\gamma_E$ of~\eqref{eq:regint} has been absorbed in $\mu$:
\begin{equation}
B(k)=\mathcal Q_2\big(\ln k+\gamma_E+\ln2\big)+\frac{k^4}{2}-\frac{2k^2}{3}-\frac{11}{240}+\frac{17}{15360\,k^2}+\mathcal O(k^{-4}).
\label{eq:Basym}
\end{equation}
The classical Love number~\eqref{eq:chicl} has a pole at $\Delta_0=3/2$ and therefore requires a scheme. We define the classical scheme by minimal subtraction of the $1/\varepsilon$ pole in the continuation in $\Delta_0$, with $(X/\mu_c)^{2\varepsilon}$ and $\mu_c=\frac12\rp E_b\,\mu$, so that the same $\mu$ appears on both sides:
\begin{equation}
\lambda_0^{\ncl}(T;\mu)=(\rp E_b)^2k^2\Big[-\frac1{16}\ln\frac k\mu+\frac{f_0}{4}\Big],\qquad f_0=\frac{\ln2}{2}-\frac38 .
\end{equation}
Matching~\eqref{eq:lam32} with~\eqref{eq:Basym} at orders $k^4$, $k^2\ln k$ and $k^2$ (the classical orders, since $(\rp E_bk)^2\propto T^2$ is independent of $\hbar$) fixes
\begin{equation}
P_0(k^2)=(\rp E_b)^2\Big[-\frac{k^4}{32}+p_2\,k^2+p_0\Big],\qquad p_2=\frac{\ln2-\gamma_E}{16}-\frac{5}{96}.
\label{eq:P0}
\end{equation}
The $\ln\mu$ dependence cancels in the $k^2$ term. The constant $p_0$ multiplies $(\rp E_b)^2\propto\hbar^2$, is not determined by classical matching and remains a scheme constant. At $E\gg E_b$,
\begin{equation}
\lambda_0=\lambda_0^\ncl(T;\mu)+\frac{(\rp E_b)^2}{256}\Big[\ln\frac{\mu}{k}+\gamma_E+\ln2-\frac{11}{15}\Big]+p_0(\rp E_b)^2+\frac{17\,(\rp E_b)^2}{245760\,k^2}+\mathcal O(k^{-4}).
\label{eq:qcorr}
\end{equation}
The leading quantum correction is a logarithm of the energy, $-\frac{(r_+E_b)^2}{512}\ln(E/E_b)$, which cannot be removed by counterterms; the remainder decays as $E_b/E$. Figure~\ref{fig:static}(a) shows the running normalized by $B_0$.

%=====================================================================
\section{\texorpdfstring{Frequency-dependent running for integer $\Delta_0$}{Frequency-dependent running for integer Delta0}}
\label{sec:dyn}
%=====================================================================
\subsection{The logarithmic coefficient}
Using $\frac{p-q}{(p-q)^2-\varpi^2}=\frac12\sum_{\sigma=\pm}\frac{1}{p-(q+\sigma\varpi)}$ in~\eqref{eq:GR} together with~\eqref{eq:Fasym}, the integrand becomes a sum of simple poles at $p_\sigma=q+\sigma\varpi$. For each pole the regulated integral is
\begin{multline}
\PV\!\!\int_0^\infty\!\dd p\,\frac{\ee^{-\epsilon p}\,2\pi^2\,\mathcal Q_N(p;k^2)}{p-p_\sigma}=2\pi^2\,\mathcal Q_N(p_\sigma;k^2)\big[-\ln(\epsilon p_\sigma)-\gamma_E\big]\\
+\;\big(\text{powers }\epsilon^{-m}\text{ with polynomial coefficients}\big)+\text{finite},
\label{eq:regint}
\end{multline}
where $\mathcal Q_N(p;k^2)=\mathcal Q_N(p_\sigma;k^2)+(p-p_\sigma)[\dots]$ and $\PV\!\int_0^\infty\ee^{-\epsilon p}\dd p/(p-p_\sigma)=-\ee^{-\epsilon p_\sigma}\mathrm{Ei}(\epsilon p_\sigma)=-\ln(\epsilon p_\sigma)-\gamma_E+\mathcal O(\epsilon)$ have been used. The coefficient of $\ln(1/\epsilon)$ comes from the region $p\to\infty$ and therefore also holds when $p_\sigma=q-\varpi<0$, where only the finite part changes ($\ln p_\sigma\to\ln|p_\sigma|$). The coefficient of $\ln\mu$ in $\hat\chi_0$ is therefore
\begin{equation}
B_0^{\rm dyn}=2\pi^2\,\mathcal N_\Delta(\rp E_b)^{2\Delta-1}\,S_\Delta(\varpi,k^2),\qquad S_\Delta\equiv\sum_{\sigma=\pm}\mathcal Q_N\big(k^2+\sigma\varpi;k^2\big).
\end{equation}
At $\Delta_0=3/2$, $S_{3/2}=(16k^2+16\varpi^2+1)/8$, which reduces to $2\mathcal Q_2$ at $\varpi=0$ and reproduces $B_0$ above.

\subsection{\texorpdfstring{Integer $\Delta_0=n+1$}{Integer Delta0=n+1}}
For $\Delta=n+1$, $|\Gamma(\Delta+\ii x)|^2=\frac{\pi x}{\sinh\pi x}\prod_{j=1}^n(j^2+x^2)$ and, with $x_\pm=\sqrt p\pm k$, $(j^2+x_+^2)(j^2+x_-^2)=R_j(p)\equiv(p-q+j^2)^2+4j^2q$. Hence
\begin{align}
\mathcal Q_{2n+1}(a;k^2)&=(a-q)\prod_{j=1}^nR_j(a),\\
S_{n+1}&=\varpi\big[\mathcal R(\varpi)-\mathcal R(-\varpi)\big],\qquad \mathcal R(x)=\prod_{j=1}^n\big[(j^2+x)^2+4j^2k^2\big].
\end{align}
$S_{n+1}$ vanishes at $\varpi=0$, so there is no static logarithm, and it is even in $\varpi$. To first order, $\mathcal R(\varpi)-\mathcal R(-\varpi)=4\varpi\,\mathcal R(0)\sum_j(j^2+4k^2)^{-1}+\mathcal O(\varpi^3)$ with $\mathcal R(0)=\prod_jj^2(j^2+4k^2)\equiv P_n(k^2)$, so that $S_{n+1}=4\varpi^2P_n(k^2)\sum_{j=1}^n(j^2+4k^2)^{-1}+\mathcal O(\varpi^4)$. With $\varpi=2\omega/E_b$ and~\eqref{eq:Ndelta},
\begin{equation}
B_0^{\rm dyn}(\Delta_0=n+1)=\frac{8}{\pi}\,\frac{n!\,(n+1)!}{(2n)!\,(2n+2)!}\;(\rp E_b)^{2n+1}\Big(\frac{\omega}{E_b}\Big)^2P_n(k^2)\sum_{j=1}^n\frac1{j^2+4k^2}\;+\mathcal O(\omega^4).
\label{eq:Bdyn}
\end{equation}
Every factor in~\eqref{eq:Bdyn} is positive for $k^2\ge0$, so $B_0^{\rm dyn}>0$ at leading order in $\omega$ for all integer $\Delta_0\ge2$ and at every energy; the expansion in $\omega$ applies for $|\omega|\ll E_b$ together with $\rp|\omega|\ll1$. The first two cases are
\begin{align}
\Delta_0=2\ (a=1):\quad & B_0^{\rm dyn}=\frac{\rp E_b\,(\rp\omega)^2}{3\pi},\label{eq:dyn2}\\
\Delta_0=3\ (a=\sqrt3):\quad & B_0^{\rm dyn}=\frac{(16E/E_b+5)\,(\rp E_b)^3(\rp\omega)^2}{45\pi}.\label{eq:dyn3}
\end{align}
For $\Delta_0=2$ the coefficient is independent of $E$. The classical origin is the $\omega\neq0$ pole of $\Gamma(1-\Delta_0-\ii w_T)$ in~\eqref{eq:chicl}. The string benchmarks thus have no static logarithm but a definite running of the Love number proportional to $\omega^2\ln\mu$.

%=====================================================================
\section{Threshold, late-time tail and absorption}
\label{sec:thr}
%=====================================================================
\subsection{\texorpdfstring{Branch point at $\omega=E$}{Branch point at omega=E}}
The imaginary part contains $-F_\Delta(q-\varpi)\Theta(q-\varpi)$, and $F_\Delta(p)\simeq2\pi\sqrt p\,|\Gamma(\Delta+\ii k)|^4$ as $p\to0$. The response therefore has a square-root branch point where $q-\varpi=0$, i.e.\ at $\omega=E$, corresponding to stimulated emission down to the ground state with density of states $\rho(E-\omega)\propto\sqrt{E-\omega}$. Near the threshold $\Imag\hat\chi_0\propto-\sqrt{E-\omega}$, and the real part is non-analytic by the Kramers--Kronig relations.

\subsection{Late-time tail}
\begin{figure}[tbp]
\centering
\includegraphics[width=\textwidth]{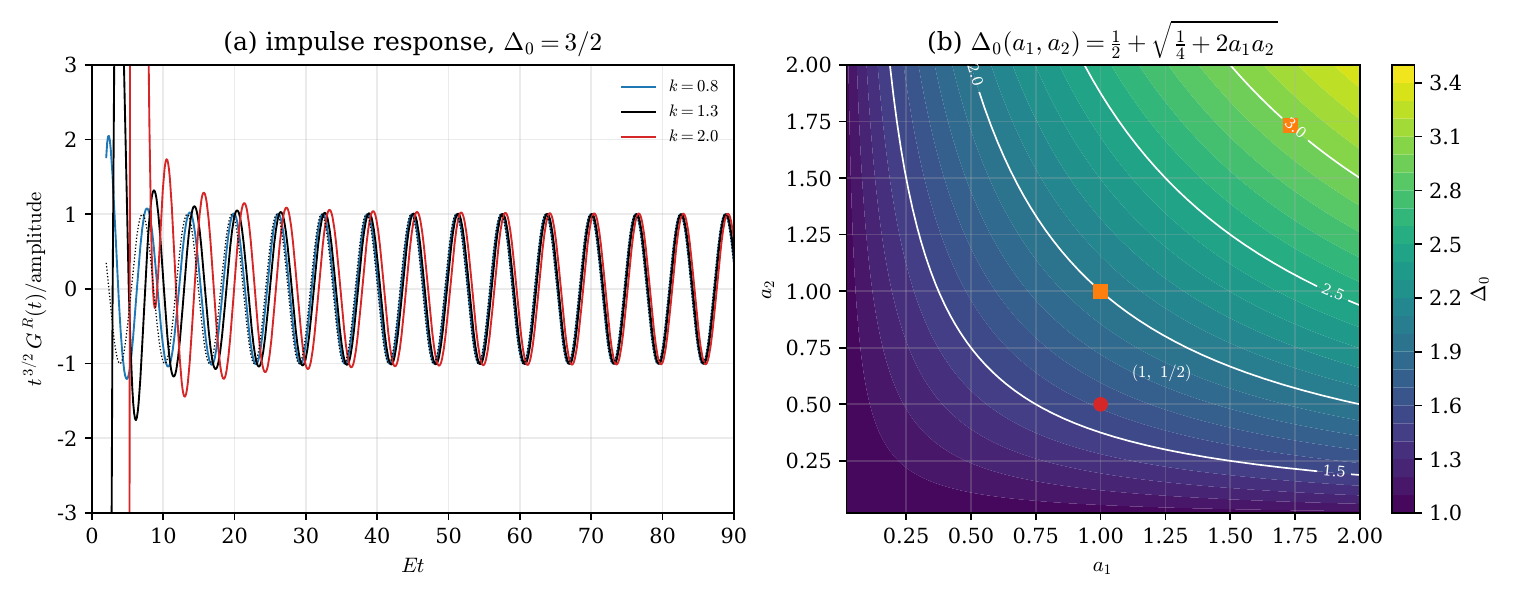}
\caption{(a) Impulse response $G^R(t)$ at $\Delta_0=3/2$, multiplied by $t^{3/2}$ and normalized by the tail amplitude of eq.~\eqref{eq:tail}, for $k=0.8,1.3,2.0$; the dotted line is $\sin(3\pi/4-Et)$. (b) The dimension $\Delta_0(a_1,a_2)$ for two gauge fields with dilaton couplings $a_1,a_2$; markers show $(1,\tfrac{1}{2})$ (golden ratio), the heterotic point $(1,1)$ and the KK point $(\sqrt3,\sqrt3)$.}
\label{fig:time}
\end{figure}

In the time domain the retarded function is, with $\tau=E_bt/2$,
\begin{equation}
G^R(t)=A_\Delta\,\Theta(t)\int_0^\infty\!\dd p\,F_\Delta(p)\,\sin[(p-q)\tau].
\end{equation}
The only non-analyticity of the integrand in the physical region is the $\sqrt p$ edge at $p=0$, which gives
\begin{equation}
G^R(t)\simeq-\pi^{3/2}A_\Delta\Big(\frac{2}{E_b}\Big)^{3/2}\big|\Gamma(\Delta+\ii k)\big|^4\,t^{-3/2}\sin\!\Big(Et-\frac{3\pi}{4}\Big),\qquad t\gg E_b^{-1}.
\label{eq:tail}
\end{equation}
The exponent $-3/2$ is independent of $\Delta_0$ at any $E>0$; the amplitude depends on $\Delta_0$ and $E$. The oscillation frequency is the black-hole energy $E$. The tail decays more slowly than the late-time behavior $t^{-(2\Delta_0+1)}$ expected in the classical problem from the analytic continuation of Price's law~\cite{Price:1972pw} to $\ell=\Delta_0-1$, so it dominates at late times. Figure~\ref{fig:time}(a) shows the impulse response at $\Delta_0=3/2$, computed from the closed form of $F_{3/2}$ with the polynomial part summed analytically; the initial transient gives way to the tail by $Et\sim30$.

\subsection{Absorption of s-waves from a three-region matching}
For $\rp\omega\ll1$ the wave equation separates into three regions.
\begin{enumerate}
\item \emph{Throat} ($r-r_+\ll\rp$): Schwarzian-dressed AdS$_2$, summarized by $b/a=2\hat\chi_0(\omega)$.
\item \emph{Intermediate} ($\rp\ll r\ll\omega^{-1}$): the static solution $\Phi=a\,w^{\Delta_0-1}+b\,w^{-\Delta_0}$ of~\eqref{eq:farzone}, which for $r\gg\rp$ behaves as $\Phi\simeq(a+b)+[\Delta_0b-(\Delta_0-1)a]\rp/r$.
\item \emph{Asymptotic} ($r\gg\rp$): the potential $\propto\rp^2/r^4$ and the corrections to $f$ are of relative order $\rp\omega$, so $\Phi=\alpha\,j_0(\omega r)+\beta\,y_0(\omega r)$ with $j_0(x)=\sin x/x$ and $y_0(x)=-\cos x/x$.
\end{enumerate}
For $\omega r\ll1$, $y_0\simeq-1/(\omega r)$, and matching the constant and $1/r$ terms gives
\begin{equation}
\alpha=a+b,\qquad \beta=-\omega\rp\,\big[\Delta_0\,b-(\Delta_0-1)\,a\big].
\end{equation}
The incident ($\ee^{-\ii\omega r}$) and reflected ($\ee^{+\ii\omega r}$) amplitudes are $(\ii\alpha-\beta)/2$ and $-(\ii\alpha+\beta)/2$, so for $|\beta|\ll|\alpha|$ the absorption probability is
\begin{equation}
\mathcal P=1-|R|^2=\frac{4\,\Imag(\alpha\beta^*)}{|\ii\alpha-\beta|^2}\simeq-4\,\Imag\frac{\beta}{\alpha}.
\end{equation}
To first order in $b/a$ (valid for $|b/a|\ll1$), $\beta/\alpha=-\omega\rp[-(\Delta_0-1)+(2\Delta_0-1)\,b/a]$, and the real constant drops out of the imaginary part:
\begin{align}
\mathcal P&=4\,\rp\omega\,(2\Delta_0-1)\,\Imag\frac ba=8\,\rp\omega\,(2\Delta_0-1)\,\Imag\hat\chi_0(\omega),\\
\sigma_{\rm abs}^{(0)}(\omega)&=\frac{\pi\mathcal P}{\omega^2}=8\pi\rp\,(2\Delta_0-1)\,\frac{\Imag\hat\chi_0(\omega)}{\omega}.\label{eq:sigma}
\end{align}
The factor $(2\Delta_0-1)$ is the Wronskian of $w^{\Delta_0-1}$ and $w^{-\Delta_0}$. For $\Delta_0=1$ the classical response $\Imag\hat\chi_0^\ncl=\rp\omega/2$ gives $\sigma^{(0)}_{\rm abs}=4\pi\rp^2$, the horizon area~\cite{Das:1996we}. Eq.~\eqref{eq:sigma} was compared with a direct numerical integration of the wave equation on the non-extremal background (Appendix~\ref{app:num}) and agrees to within the expected $\mathcal O(\delta/\rp)$ corrections, where $\delta=r_+-r_-$.

At small $\omega$ the quantum correction is the ratio~\eqref{eq:nuratio}: $\sigma_{\rm abs}^{(0)}/\sigma_{\rm abs}^{(0),\ncl}=\nu_0/\nu_0^\ncl\propto(E/E_b)^{-(\Delta_0-1/2)}$ for $E\ll E_b$, as long as the response stays in the linear regime, $|\hat\chi_0(\omega)|\ll1$ (equivalently $\mathcal P\ll1$). A near-extremal black hole at very low energy therefore absorbs more s-wave quanta than the classical thermal value; for $\Delta_0=1$ this is the enhancement $\coth2\pi k+1/(2\pi k)$ found in~\cite{Cano:2026jhep076}.

%=====================================================================
\section{Examples beyond the single dilaton}
\label{sec:two}
%=====================================================================
\subsection{Two gauge fields with different dilaton couplings}
Consider two gauge fields coupled to one dilaton, with $Q^2(\Phi)=q_1^2\,\ee^{-2a_1\Phi}+q_2^2\,\ee^{2a_2\Phi}$, $a_1,a_2>0$ and $q_1q_2\neq0$ (so that a finite attractor point exists); the first field carries electric and the second magnetic charge. The critical point satisfies $a_1\mathcal A=a_2\mathcal B$ with $\mathcal A=q_1^2\ee^{-2a_1\Phi_h}$ and $\mathcal B=q_2^2\ee^{2a_2\Phi_h}$, so that $Q^2=\mathcal A(a_1+a_2)/a_2$ and $\partial_\Phi^2Q^2=4a_1^2\mathcal A+4a_2^2\mathcal B=4a_1(a_1+a_2)\mathcal A$. Equation~\eqref{eq:mass} gives
\begin{equation}
m^2\rp^2=2a_1a_2,\qquad \Delta_0(a_1,a_2)=\frac12+\sqrt{\frac14+2a_1a_2}.
\end{equation}
For $a_1=a_2$ this is~\eqref{eq:Delta0}. A two-derivative action already yields irrational dimensions: $a_1=1$, $a_2=\tfrac12$ gives $\Delta_0=(1+\sqrt5)/2$. For such values $\lambda_0$ is finite and scheme independent, there is no logarithm at any frequency, and $\lambda_0\to\lambda_0^\ncl$ with corrections of order $E_b/E$ (Sec.~\ref{sec:static}). Integer $\Delta_0=n+1$ requires $a_1a_2=n(n+1)/2$ and half-integer $\Delta_0=n+\frac12$ requires $a_1a_2=(4n^2-1)/8$ (Fig.~\ref{fig:time}b). The algebra uses only the two couplings; whether the truncation arises from a specific $\mathcal N=2$ or type IIA compactification is not addressed.

\subsection{The dilaton--axion sector of the heterotic charge function}
For the toroidally compactified heterotic string the four-dimensional action of~\cite{Heidenreich:2026jhep081} (eq.~(5.22)) contains, besides the dilaton kinetic term $-\frac{1}{2\kappa_4^2}\,2(\nabla\Phi_4)^2=-\frac{1}{2\kN}(\nabla\Phi_4)^2$, an axion term $-\frac{f_\vartheta^2}{2}\ee^{4\Phi_4}(\nabla\vartheta)^2$. Here $\vartheta$ denotes the axion (called $\chi$ in~\cite{Heidenreich:2026jhep081}; the symbol is changed to avoid confusion with the response $\hat\chi_0$), and $f_\vartheta=1/(2\pi\sqrt{2\kappa_4^2})=1/(4\pi\sqrt{\kN})$ is the constant $f_\chi$ of that reference. In the normalization of~\eqref{eq:action}, $G_{\Phi\Phi}=1/\kN$ and $G_{\vartheta\vartheta}=f_\vartheta^2\,\ee^{4\Phi_4}=\ee^{4\Phi_4}/(16\pi^2\kN)$. The charge function, eq.~(5.25) of~\cite{Heidenreich:2026jhep081}, is
\begin{equation}
Q^2=2\pi\ee^{2\Phi_4}\,\phi^{AB}\Big(Q_A-\frac{\vartheta}{2\pi}P_A\Big)\Big(Q_B-\frac{\vartheta}{2\pi}P_B\Big)+2\pi\ee^{-2\Phi_4}\,\phi_{AB}P^AP^B,\qquad P_A=\eta_{AB}P^B .
\end{equation}
Here $\eta$ is the $\mathrm{O}(n,m)$ metric with $\eta^2=\mathbb 1$, and $\phi$ is a symmetric positive-definite matrix with $\phi\eta\phi=\eta$, so that $\phi^{AB}=\eta^{AC}\phi_{CD}\eta^{DB}$ and hence $\phi^{AB}P_AP_B=\phi_{AB}P^AP^B$. Holding $\phi_{AB}$ fixed, write $Q^2=2\pi[\ee^{2\Phi_4}S(\vartheta)+\ee^{-2\Phi_4}V]$ with $S$ quadratic in $\vartheta$ and $V=\phi_{AB}P^AP^B$ independent of it. The critical point is
\begin{equation}
\vartheta_h=2\pi\,\frac{Q\!\cdot\!P}{P\!\cdot\!P},\qquad \ee^{4\Phi_h}=\frac{V}{S_{\min}},\qquad S_{\min}=\frac{D_\phi}{P\!\cdot\!P},\qquad D_\phi=(Q\!\cdot\!Q)(P\!\cdot\!P)-(Q\!\cdot\!P)^2>0,
\end{equation}
with dot products taken with $\phi^{AB}$ and $D_\phi>0$ required for a non-degenerate attractor point (it fails only if $Q$ and $P$ are parallel). Since $\partial_\vartheta Q^2=2\pi\ee^{2\Phi_4}S'(\vartheta)$ vanishes at $\vartheta_h$ for all $\Phi_4$, the mixed derivative vanishes and the $(\Phi_4,\vartheta)$ block of the mass matrix is diagonal. The dilaton has $m_\Phi^2\rp^2=2$. For the axion, $\partial_\vartheta^2Q^2=\ee^{2\Phi_4}(P\!\cdot\!P)/\pi$ and $Q^2=4\pi\ee^{2\Phi_h}S_{\min}$, so eq.~\eqref{eq:mass} gives
\begin{equation}
m_\vartheta^2\rp^2=\frac{G^{\vartheta\vartheta}\partial_\vartheta^2Q^2}{2\kN Q^2}=\frac{2\ee^{-4\Phi_h}(P\!\cdot\!P)}{S_{\min}}=\frac{2\,P\!\cdot\!P}{V}=2 .
\end{equation}
Hence $\Delta_\vartheta=\Delta_\Phi=2$ for any pair of charges with $D_\phi>0$. The equality of the two masses is the isotropy of the Hessian on the axion--dilaton plane, as expected for a sigma model with $\mathrm{SL}(2,\mathbb R)$ isometry. Mixing between $(\Phi_4,\vartheta)$ and the matrix moduli $\phi_{AB}$ arises because $\phi^{AB}$ and $\phi_{AB}$ enter with opposite powers; it requires the full $\mathrm{O}(n,m)$ Hessian. For a generic two-field Hessian $M=G^{-1}\partial\partial Q^2/(2\kN Q^2)$, the eigenvalues are $m_\pm^2\rp^2=\frac12[\mathrm{tr}\,M\pm\sqrt{(\mathrm{tr}\,M)^2-4\det M}]$, and each eigenmode contributes to $\nu_0$ and $\lambda_0$ with its own $\Delta_\pm=\frac12+\sqrt{\frac14+m_\pm^2\rp^2}$, weighted by the overlap of the source with the eigenvector.

%=====================================================================
\section{Discussion}
\label{sec:disc}
%=====================================================================
In the monopole sector the response is organized by the dimension $\Delta_0$ together with the scales $r_+$, $E_b$, $E$ and $\omega$. Half-integer $\Delta_0$ gives a static running; every integer $\Delta_0\ge2$ runs only at $\omega\ne0$, with a positive $\omega^2\ln\mu$ coefficient at leading order; generic $\Delta_0$ gives a finite, scheme-independent response that approaches the classical thermal Love number as $E_b/E$. When several moduli are present their masses mix and each eigenmode contributes with its own $\Delta_0$. Breaking the shift symmetry does not by itself make the extremal response non-zero: $\lambda_0^\ncl(T)\to0$ as $T\to0$, and at $E\sim E_b$ the response is entirely quantum. The common features are a low-energy enhancement of dissipation and of the s-wave absorption cross section, a late-time tail with exponent $-3/2$, and, at half-integer $\Delta_0$, a leading quantum logarithm proportional to $(r_+E_b)^2\ln(E/E_b)$.

%=====================================================================
\section{Open questions}
\label{sec:outlook}
%=====================================================================
\begin{itemize}
\item \textbf{Fluctuations of the horizon moduli.} The variance of the horizon moduli induced by the Schwarzian mode requires the coincident-point bulk two-point function of the dressed throat, a UV-divergent local quantity whose finite part depends on a renormalization prescription. It is not determined by the boundary-operator correlators used here.
\item \textbf{Higher multipoles.} For $\ell\ge1$ the moduli mix with the photon and the graviton. For a single $U(1)$ the mixing coefficient is proportional to $\partial_iQ^2$ and vanishes at the attractor, so the mixing requires several gauge fields; the RN gravito-electromagnetic mixing is already present at $m=0$.
\item \textbf{Conformal boundary conditions.} Conformal boundary conditions on a cutoff surface~\cite{Caceres:2026jhep077}, developed there for three-dimensional gravity, might fix the scheme constant $p_0$ in four dimensions.
\item \textbf{Moduli excursions and the weak gravity conjecture.} Classically the horizon value is independent of $\phi_\infty$~\cite{Heidenreich:2026jhep081}. Whether quantum corrections of the type studied here affect the allowed excursions, and the WGC~\cite{ArkaniHamed:2006dz,Heidenreich:2015nta}, is a separate question.
\item \textbf{Mixing with matrix moduli and non-supersymmetric attractors.} The mixing of $(\Phi_4,\vartheta)$ with the matrix moduli $\phi_{AB}$ of the heterotic charge function, and non-supersymmetric attractors whose masses give generic non-integer $\Delta_0$, remain to be analyzed.
\end{itemize}

\section*{CRediT authorship contribution statement}
\textbf{Hoang Van Quyet:} Conceptualization, Methodology, Software, Formal analysis, Investigation, Visualization, Writing -- original draft, Writing -- review \& editing.

\section*{Declaration of competing interest}
The author declares that he has no known competing financial interests or personal relationships that could have appeared to influence the work reported in this paper.

\section*{AI disclosure statement}
During the preparation of this work, the author used Claude (Anthropic) in order to improve readability and language. After using this tool, the author reviewed and edited the content as needed and take full responsibility for the content of the publication.

\section*{Data availability}
The numerical code and the data underlying all figures and tables are available from the corresponding author upon reasonable request.

\section*{Funding}
This research received no specific grant from any funding agency in the public, commercial, or not-for-profit sectors.

%=====================================================================
\appendix
\section{Normalization and linearized moduli equation at the attractor point}
\label{app:mass}
Consider~\eqref{eq:action}, with the gauge term $-\frac14\mathfrak f_{ab}F^a_{\mu\nu}F^{b\,\mu\nu}$, on a background with metric function $f=(1-r_+/r)(1-r_-/r)$ and Gauss-law fields $\mathfrak f_{ab}F^b_{tr}=q_a/(4\pi r^2)$, $F^a_{\theta\varphi}=p^a\sin\theta/(4\pi)$. The energy density seen by the moduli is $\rho=U=Q^2(\phi)/(32\pi^2r^4)$. Varying the action gives $G_{ij}\Box\phi^j+\tfrac12\partial_iG_{jk}\nabla\phi^j\!\cdot\!\nabla\phi^k=\partial_iU$, where $\partial_iU=\frac14\partial_i\mathfrak f_{ab}F^a_{\mu\nu}F^{b\,\mu\nu}$ at fixed charges, and the Einstein equations $G^\mu{}_\nu=2\kN T^\mu{}_\nu$. For constant $\phi$ the latter reduce to the single condition $r_+r_-=\kN Q^2/(16\pi^2)$, which gives $\rp^2=\kN Q^2/(16\pi^2)$, $S_0=4\pi^2\rp^2/\kN=Q^2/4$ and $\rp E_b=4\pi/Q^2$. These relations, including the scalar equation, were verified symbolically for the metric above; they agree with eq.~(2.19) of~\cite{Heidenreich:2026jhep081}. At the critical point $\partial_iU=0$, so $\delta\phi^i$ obeys a linear equation with source $\partial_i\partial_jU\,\delta\phi^j$, and its couplings to $\delta g_{\mu\nu}$ and $\delta A^a_\mu$ at linear order carry $\partial_iU$ or $\partial_i\mathfrak f_{ab}F^aF^b\propto\partial_iQ^2$ and vanish. On AdS$_2\times S^2$ with radii $\rp$ this gives
\begin{equation}
(m^2)^i{}_j=G^{ik}\partial_k\partial_jU=\frac{G^{ik}\partial_k\partial_jQ^2}{32\pi^2\rp^4}=\frac{1}{\rp^2}\,\frac{G^{ik}\partial_k\partial_jQ^2}{2\kN Q^2},
\end{equation}
which is eq.~\eqref{eq:mass}; the ratio $\partial\partial Q^2/Q^2$ is independent of the overall normalization of $Q^2$. For the dilaton, $\partial_\phi=\sqrt{\kN}\partial_\Phi$ and $m^2\rp^2=\partial_\Phi^2Q^2/2Q^2=2a^2$. On the full extremal RN background the same potential gives $m^2(r)=\Delta_0(\Delta_0-1)\rp^2/r^4$, the equation of Sec.~\ref{sec:farzone}.

\section{\texorpdfstring{Asymptotics of $F_\Delta$ and closed forms at $\Delta=3/2$ and $\Delta=2$}{Asymptotics of FDelta and closed forms at Delta=3/2 and Delta=2}}
\label{app:asym}
For $\Delta=3/2$, $|\Gamma(\tfrac32+\ii x)|^2=\pi(\tfrac14+x^2)/\cosh\pi x$. With $u=\sqrt p$ and $\cosh\pi(u+k)\cosh\pi(u-k)=\tfrac12[\cosh2\pi u+\cosh2\pi k]$,
\begin{equation}
F_{3/2}=2\pi^2\,\mathrm{Poly}(p)\,\frac{\sinh2\pi u}{\cosh2\pi u+\cosh2\pi k},\qquad \mathrm{Poly}(p)=(u^2+k^2+\tfrac14)^2-4u^2k^2 ,
\end{equation}
so that $c_0=1$, $c_1=\tfrac12-2k^2$, $c_2=(k^2+\tfrac14)^2$ and $c_{n\ge3}=0$ up to exponentially small terms. For $\Delta=2$,
\begin{equation}
F_2=2\pi^2(p-q)\,\big[p^2+2(1-k^2)p+(1+k^2)^2\big]\,\frac{\sinh2\pi u}{\cosh2\pi u-\cosh2\pi k}.
\label{eq:F2}
\end{equation}
For general $\Delta$ the Stirling expansion gives $c_1$ as in~\eqref{eq:Fasym} and
\begin{equation}
c_2=\frac{(\Delta-1)(2\Delta-1)}{90}\Big[10\Delta^4-24\Delta^3+14\Delta^2+3\Delta-60\Delta^2k^2+120\Delta k^2+90k^4\Big],
\end{equation}
which gives $(k^2+\frac14)^2$ at $\Delta=\frac32$ and $1+3k^4$ at $\Delta=2$.

\section{\texorpdfstring{Large-$k$ expansion of the principal-value integral}{Large-k expansion of the principal-value integral}}
\label{app:pv}
Write $R_{3/2}/(2\pi^2)=-\mathrm{Poly}\,g$ with $g=(\ee^{-2\pi u}+\cosh2\pi k)/(\cosh2\pi u+\cosh2\pi k)$. For large $k$, $g=f(2\pi(u-k))$ with $f(y)=1/(1+\ee^{y})$ up to $\mathcal O(\ee^{-2\pi k})$. In $u=\sqrt p$, $2u/(u^2-k^2)=1/(u-k)+1/(u+k)$. Splitting $h(u)=\mathrm{Poly}(u^2)=h(k)+[h(u)-h(k)]$, the expansion uses three ingredients: (i) $\PV\!\int_{-k}^{\infty}f(2\pi x)\dd x/x=-\ln k-\ln4-\gamma_E$, which follows from $\int_0^{\Lambda}\tanh(\pi x)\dd x/x=\ln\Lambda+\ln4+\gamma_E+o(1)$; (ii) the Sommerfeld expansion $\int Hf=\int^kH+\tfrac1{24}H'(k)+\tfrac7{5760}H'''(k)+\tfrac{31}{967680}H^{(5)}(k)+\dots$ for smooth $H$; (iii) $\int_0^k\dd u/(u+k)=\ln2$. The result is eq.~\eqref{eq:Basym}.

\section{Numerical checks}
\label{app:num}
The analytic results were tested numerically with the code used to produce the figures. The main tests are as follows.
\begin{itemize}
\item At $\Delta_0=1$ the ratio~\eqref{eq:nuratio} agrees with eq.~(1.6) of~\cite{Cano:2026jhep076} to a relative accuracy of $5\times10^{-14}$ for $10^{-3}\le E/E_b\le10^{3}$.
\item The closed form of $F_{3/2}$ and the value $\mathcal Q_2(k^2;k^2)=k^2+\frac1{16}$ were compared with the Gamma-function definition and the Stirling expansion; the coefficient $c_2$ of Appendix~\ref{app:asym} reproduces both limits.
\item The expansion~\eqref{eq:Basym} agrees with direct quadrature of $B(k)$ to a relative accuracy better than $10^{-9}$ for $4\le k\le9$.
\item The two forms of $\kappa_\Delta$ coincide to 25 digits for $\Delta=1,\,1.25,\,1.5,\,2,\,2.7,\,3.3$. A direct numerical ratio of $\Imag\hat\chi_0^\ncl$ to $\Imag\hat G^R$ at $k=160$ agrees with $\kappa_\Delta$ to $0.15$--$0.5\%$ for $\Delta=5/4,\,3/2,\,2,\,2.7$, with the expected $1/k$ approach.
\item The Legendre solution~\eqref{eq:legendre} reproduces the numerical solution of the static equation to $3\times10^{-11}$ for $(\Delta_0,\rho)=(1.5,0.9)$, $(1.3,0.95)$ and $(2.2,0.8)$.
\item For $\Delta_0=5/4$, $\lambda_0/\lambda_0^\ncl=1.0022,\,1.00054,\,1.00013$ at $k=3,6,12$, a deviation proportional to $k^{-2}$; at $k=8$ the ratios are $1.0003$ ($\Delta_0=5/4$) and $1.0007$ ($\Delta_0=1.4$).
\item With the counterterm~\eqref{eq:P0}, $\lambda_0-\lambda_0^\ncl$ agrees with the expression~\eqref{eq:qcorr} to $2\times10^{-6}$ (in units of $(r_+E_b)^2$) at $k=6$ and $9$.
\item The identity underlying~\eqref{eq:Bdyn} was verified symbolically for $n=1,\dots,6$.
\item The absorption probability~\eqref{eq:sigma} was compared with the numerical solution of the full wave equation with ingoing boundary conditions on the RN background, in units $\rp=1$. For $\delta/\rp=0.01$ and $\omega=8\times10^{-4}$ the ratio of the numerical to the predicted value is $1.009$ ($\Delta_0=1.4$) and $1.013$ ($\Delta_0=1.8$). For $\delta/\rp=0.03$ and $\omega=2\times10^{-3}$ it is $1.024$, $1.037$ and $1.013$ for $\Delta_0=1.4$, $1.8$ and $1$, consistent with relative corrections of order $\delta/\rp$.
\item The relation $m^2\rp^2=2a_1a_2$ was verified symbolically. The relations of Appendix~\ref{app:mass} ($\rho=Q^2/(32\pi^2r^4)$, the Einstein equations on the RN metric if and only if $r_+r_-=\kN Q^2/(16\pi^2)$, the scalar equation $G\Box\phi=\partial U$, and $S_0=Q^2/4$) were also verified symbolically.
\item The tail~\eqref{eq:tail} was compared with the regulated Fourier integral of $F_{3/2}$ (for $k=1.3$, $\epsilon=0.3$ the complex ratio is $0.985+0.206\ii$, $0.996+0.103\ii$, $0.999+0.052\ii$ at $\tau=40,80,160$, approaching $1$ as $1/\tau$) and with the exact impulse response used in Fig.~\ref{fig:time}(a).
\end{itemize}

\bibliographystyle{JHEP}
\bibliography{biblio}
\end{document}